\pdfoutput=1  
\documentclass{bvm} 

\begin{document}

\newif\ifhornAnonymous
\hornAnonymousfalse 
\newcommand{\hornTodo}[1]{{\color{blue}[TODO: #1]}}

\selectlanguage{english}

\title{Do Second-order Neural Dynamics Help Medical Image Classification?}
\subtitle{A Controlled Ablation of the Restoring Force in Three Oscillator Architectures}
\titlerunning{Second-order Neural Dynamics in Medical Imaging}

\ifhornAnonymous\else
\author{
	\fname{Michael} \lname[0009-0009-1222-1509]{Simo} \inst{1,2} \affiliation{MIRA Vision microscopy GmbH} \authorsEmail{michael.simo.seyaze@fau.de} \street{Henkestraße} \housenumber{91} \zipcode{91052} \city{Erlangen} \country{Germany} \isResponsibleAuthor,
	\fname{Mathias} \lname{Öttl} \inst{1} \affiliation{MIRA Vision microscopy GmbH} \authorsEmail{moettl@mira.vision} \street{Henkestraße} \housenumber{91} \zipcode{91052} \city{Erlangen} \country{Germany},
	\fname{Jonathan} \lname{Ganz} \inst{1} \affiliation{MIRA Vision microscopy GmbH} \authorsEmail{jganz@mira.vision} \street{Henkestraße} \housenumber{91} \zipcode{91052} \city{Erlangen} \country{Germany},
	\fname{Frauke} \lname{Wilm} \inst{1} \affiliation{MIRA Vision microscopy GmbH} \authorsEmail{fwilm@mira.vision} \street{Henkestraße} \housenumber{91} \zipcode{91052} \city{Erlangen} \country{Germany},
	\fname{Leonid} \lname{Mill} \inst{1} \affiliation{MIRA Vision microscopy GmbH} \authorsEmail{lmill@mira.vision} \street{Henkestraße} \housenumber{91} \zipcode{91052} \city{Erlangen} \country{Germany},
	\fname{Andreas} \lname{Maier} \inst{2} \affiliation{Pattern Recognition Lab, Friedrich-Alexander-Universität Erlangen-Nürnberg} \authorsEmail{andreas.maier@fau.de} \street{Martensstraße} \housenumber{3} \zipcode{91058} \city{Erlangen} \country{Germany}
}
\authorrunning{Simo et al.}
\institute{
	\inst{1} MIRA Vision microscopy GmbH, Erlangen, Germany\\
	\inst{2} Pattern Recognition Lab, Friedrich-Alexander-Universität Erlangen-Nürnberg, Germany
}
\email{michael.simo.seyaze@fau.de}
\fi

\maketitle

\begin{abstract}
	Most medical image classifiers process images in a feed-forward manner, commonly using convolutional neural networks (CNNs).
	Harmonic oscillator recurrent networks instead model activations as driven, damped oscillators with momentum and a restoring force.
	Although such networks reportedly learn faster and need fewer parameters than other recurrent models, it remains unclear whether these advantages extend to medical image classification and which of their components are responsible.
	We separate these components in a mechanistic ablation sequence that introduces a leak, a second state variable, and finally the restoring force.
	We evaluate it in three image architectures on eight MedMNIST v2 datasets at identical parameter and operation counts.
	Inside conventional CNNs, neither the second state variable nor the restoring force consistently improved the classification performance, while the sequential recurrent block increased inference latency about sixfold over the same CNN without the block.
	Only in a patch-sequence architecture did the restoring force improve performance, and there it primarily recovered a degradation introduced by the second state variable.
	Positive controls on synthetic frequency classification, electroencephalography and electrocardiography show that these dynamics can be useful when sequences carry label-relevant temporal structure, yet parameter-matched conventional networks achieved similar mean performance.
	In the tested settings, second-order dynamics offered no consistent advantage over parameter-matched CNNs, even where the restoring force substantially improved performance over the inertia control.
\end{abstract}

\section{Introduction}
\label{0000-sec-intro}

Classifiers for medical images are usually feed-forward CNNs: an image passes through a stack of layers, each transforming the previous layer's output.
Recurrent networks instead update a representation repeatedly, which can help when information must be carried across several steps.

Harmonic oscillator recurrent networks (HORN) implement this recurrent computation by modelling activations as driven, damped oscillators: each unit carries momentum and is pulled back towards a resting state.
They have been reported to learn faster, to tolerate noise better, and to need fewer parameters than non-oscillatory recurrent architectures~\cite{0000-effenberger2025}.
Related oscillator networks have been introduced for stable learning over long sequences~\cite{0000-rusch2021cornn}, oscillatory units for visual tasks~\cite{0000-miyato2025}, and resonant recurrent cells for image classification with few parameters~\cite{0000-kramer2026}.
Closest to the present study, a feed-forward Hamiltonian block with momentum was recently reported to improve MedMNIST classification~\cite{0000-mabrok2026}.

We therefore ask whether the reported HORN advantages transfer to medical image classification.
Two reasons make the answer unclear.
First, these advantages were reported against other recurrent models rather than the CNNs commonly used in medical imaging.
Second, an oscillator cell changes several components at once: it shares weights across steps, introduces a second state variable and adds a restoring force.
An observed advantage may therefore depend on several architectural changes or on the choice of baseline; parameter count, operation count and measured runtime may also rank models differently~\cite{0000-dehghani2022}.

We therefore compare a mechanistic sequence of recurrent cells, referred to below as the ladder, across three image architectures at identical parameter counts and identical convolutional/linear multiply-accumulate counts (Conv/Linear MACs). This controls for model size and Conv/Linear operation count; limitations of individual ablation steps are stated below.
Our aim is not to introduce a new state-of-the-art architecture, but to quantify the contribution of each component and determine whether its effect depends on how the recurrent block is driven.

\section{Materials and methods}
\label{0000-sec-methods}

\subsection{A ladder of recurrent cells}
\label{0000-sec-ladder}

The recurrent models update a state over $T$ steps under an input drive $u_t$; a classifier reads the final state.
In the image models the drive $u_t$, the state $x_t$ and the velocity $y_t$ are feature maps in $\mathbb{R}^{C \times H \times W}$ per example; $\omega$, $\gamma$ and $\alpha$ are learned per channel and shared across all spatial positions.
Within each host architecture, four cell variants progressively introduce leak, inertia and a restoring force (Fig.~\ref{0000-fig-arch}b).
The \emph{residual} cell only reuses its weights, $x_{t+1} = x_t + h\alpha\tanh(u_t + g K(x_t))$, with a coupling convolution $K$ across positions and channels, input gain $\alpha$, fixed scale $g$ and step size $h = 1$.
The \emph{leaky} cell multiplies $x_t$ by $(1 - 2\gamma h)$, so old information fades, and the \emph{inertia} cell adds a velocity $y$, so the state keeps moving as it was.
The \emph{damped harmonic oscillator} (DHO) cell finally adds the restoring force $-\omega^2 x_t$, which pulls the state back towards rest and lets it oscillate,
\begin{align}
	y_{t+1} & = e^{-2\gamma h}\, y_t + h \left[ \alpha \tanh\!\bigl(u_t + g\, K(y_t)\bigr) - \omega^2 x_t \right] \label{0000-eq-dho-y} \\
	x_{t+1} & = x_t + h\, y_{t+1} \label{0000-eq-dho-x}
\end{align}
with $x_0 = y_0 = 0$ and trainable per-channel $\omega$, $\gamma$ and $\alpha$; the inertia cell is Equations~\ref{0000-eq-dho-y} and~\ref{0000-eq-dho-x} without the restoring force.
The DHO cell is the HORN oscillator~\cite{0000-effenberger2025}, with the coupling acting on the velocity as there, but with damping and the restoring force outside the nonlinearity, as in coupled oscillatory recurrent networks~\cite{0000-rusch2021cornn}.
Damping is kept positive by reparameterisation and $\omega$, an angular frequency per step, is constrained to the stability region of the uncoupled cell, which does not guarantee stability of the coupled network.

The step from inertia to DHO isolates the restoring force exactly.
The step from leaky to inertia adds the velocity, changes the damping factor from $(1 - 2\gamma h)$ to $e^{-2\gamma h}$, and moves the coupling from $K(x_t)$ to $K(y_t)$; it therefore approximates rather than isolates the second state variable.
Unused intrinsic parameters are retained to match allocated parameter counts. Conv/Linear MACs are also identical within each architecture, whereas state memory and element-wise operations differ, so we do not claim identical computational cost.

\subsection{Where the recurrent block sits}
\label{0000-sec-arch}

\begin{figure}[b]
	\centering
	\includegraphics[width=\textwidth]{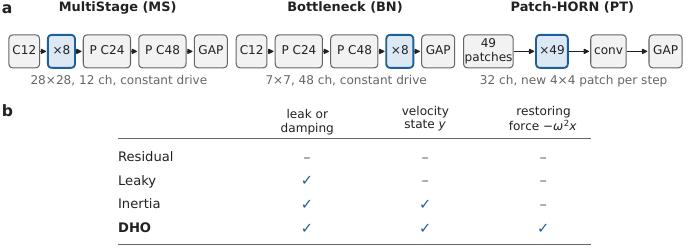}
	\caption{(a)~The three host architectures; the highlighted box is the recurrent block with its step count. C12 is a convolution stage with 12 channels, P a $2 \times 2$ max pooling and GAP global average pooling. MultiStage (MS) and Bottleneck (BN) refine a constant drive, Patch-HORN (PT) receives a new patch per step. (b)~The ablation sequence.}
	\label{0000-fig-arch}
	\altText{Schematic in two panels. Panel a shows three chains of boxes. MultiStage: convolution with 12 channels, a highlighted recurrent block with 8 steps, then pooling and convolutions with 24 and 48 channels and global average pooling, labelled 28 by 28 pixels, 12 channels, constant drive. Bottleneck: the three convolution stages first, then the highlighted block with 8 steps, labelled 7 by 7 pixels, 48 channels, constant drive. Patch-HORN: 49 patches, the highlighted block with 49 steps, a convolution and global average pooling, labelled 32 channels, new 4 by 4 patch per step. Panel b is a table with rows Residual, Leaky, Inertia and DHO and columns leak or damping, velocity state and restoring force; each row adds one check mark, and only DHO has all three.}
\end{figure}

The same recurrent cell can serve different roles depending on whether its drive remains constant or changes between steps, so we use three host architectures (Fig.~\ref{0000-fig-arch}a).

\emph{MultiStage (MS)} places the block early in a small three-stage CNN and holds its drive constant over all $T = 8$ steps, so the block refines one representation; this is the setting closest to current practice, a recurrent module added to an ordinary CNN.

\emph{Bottleneck (BN)} places the same block after the last stage instead, again with a constant drive, and asks whether it is more useful on a small, abstract representation than on a large, early one.

\emph{Patch-HORN (PT)} takes the image as a sequence of 49 patches, one per step ($T = 49$), so the drive changes every step and the state must accumulate information across the image.

The coupling is depthwise-separable in MS and BN and a plain convolution in PT, each followed by group normalisation and a sigmoid linear unit.
The block holds 2, 18 and 73\ts\% of the parameters of MS, BN and PT, so the same change of cell weighs differently in each.

TinyCNN-12 is MS without the recurrent block; TinyCNN-14 widens the same backbone.
We add a ResNet-20~\cite{0000-he2016} of base width 4 at a similar parameter count and, as context, a ResNet-18 adapted to $28 \times 28$ inputs.

\subsection{Data, training and evaluation}
\label{0000-sec-protocol}

We use eight image datasets from MedMNIST v2, all at $28 \times 28$ pixels and with their official splits~\cite{0000-yang2023,0000-yang2021}.
The exploratory study used BloodMNIST~\cite{0000-acevedo2020}, PathMNIST~\cite{0000-kather2019} and OrganAMNIST~\cite{0000-bilic2023,0000-xu2019} to cover different modalities; this rationale was not prospectively documented.
Five further datasets, DermaMNIST~\cite{0000-tschandl2018}, OCTMNIST~\cite{0000-kermany2018}, RetinaMNIST~\cite{0000-liu2022}, TissueMNIST~\cite{0000-ljosa2012} and OrganSMNIST~\cite{0000-bilic2023,0000-xu2019}, were added by the pre-specified criterion of a ResNet-18 test accuracy below 0.80 under our training, which selects the datasets with the most headroom.
Intensities are scaled to $[-1, 1]$, no augmentation is used, RetinaMNIST's ordinal grades are treated as five nominal classes, and all image models are trained with cross-entropy.
The architectures come from the same exploratory phase, mainly on CIFAR-10, whose results we do not use as evidence; both final protocols, including their analysis code, were fixed before their runs.

All image models use AdamW with a cosine schedule for 40 epochs at batch size 512.
Only the learning rate is tuned, per model on the PathMNIST validation split with a separate development seed, over five rates from 0.003 to 0.3 (four from 0.0003 to 0.01 for ResNet-18), and then kept for all datasets; it lay at the grid edge only for ResNet-20 and PT-Residual.
Each run evaluates the epoch with the highest validation macro-averaged one-versus-rest area under the receiver operating characteristic curve (AUROC) once on the test set, and seeds 1--5 fix initialisation and mini-batch order for all models.
AUROC is the primary metric; differences are paired per seed and summarised with a 95\ts\% $t$-interval.
All intervals are descriptive and uncorrected for multiplicity, and quantify optimisation variability on a fixed test set rather than uncertainty over patients or samples.
Conv/Linear MACs count every convolution and linear call including all recurrent steps, but no element-wise operations or memory traffic; latency is measured at batch size 1 in float32 on an RTX 3080.
Frequencies and state statistics were extracted post hoc.

Two positive controls ask whether the dynamics can become useful when the input carries temporal structure.
The first is synthetic: a noisy sinusoid of 64 samples whose class is one of eight equal-width frequency bands, with amplitude, phase and noise carrying no class information, so only frequency determines the label; we compare 32-node cells with Conv1D networks from 1.5 to 53\ts k parameters.
The second uses recordings: the same ladder in a one-dimensional variant of the patch-sequence network on Sleep-EDF-20~\cite{0000-kemp2000,0000-goldberger2000} (EEG Fpz-Cz, 30-second epochs, five sleep stages, subject-wise split of 13, 3 and 4 subjects, macro-$F_1$, cross-entropy) and PTB-XL~\cite{0000-wagner2020} (12 leads, five diagnostic superclasses, official folds, AUROC, binary cross-entropy), with five seeds each.
For the recording tasks, we compare final-state and log-power readouts, $r_n = \log\bigl(T^{-1}\sum_t x_{t,n}^2 + 10^{-6}\bigr)$ of the position state, the latter summarising the whole trajectory rather than its endpoint, against a parameter-matched 1D CNN.
This follow-up was decided after the image results, but its protocol, comparisons, equivalence margin and analysis code were fixed before its own runs, on test sets not used before; equivalence was pre-specified as two one-sided tests at $\alpha = 0.05$ with a margin of $\pm 2$ points, decided on the 90\ts\% interval.
All datasets are public, de-identified secondary data; code, frozen configurations including exact hyperparameters and software versions, and analysis scripts are available at \texttt{github.com/msimo-mira/horn-ablation}.

\section{Results}
\label{0000-sec-results}

\subsection{The ladder in the three architectures}
\label{0000-sec-res-ladder}

\begin{figure}[b]
	\centering
	\includegraphics[width=\textwidth]{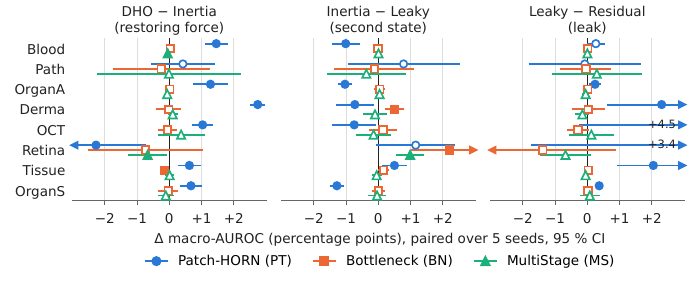}
	\caption{Each panel shows one step of the ablation sequence, each row one dataset. Markers give the mean paired difference in test AUROC over five seeds, lines the 95\ts\% confidence interval, filled markers intervals excluding zero; arrows and numbers mark values beyond the axis range.}
	\label{fig-ladder}
	\altText{Three forest plots side by side, one per ladder step: DHO minus Inertia, Inertia minus Leaky and Leaky minus Residual. Rows are the eight datasets Blood, Path, OrganA, Derma, OCT, Retina, Tissue and OrganS; each row has three markers with confidence intervals, a blue circle for Patch-HORN, an orange square for Bottleneck and a green triangle for MultiStage, on an axis from minus 3 to plus 3 percentage points. In the DHO minus Inertia panel, the Patch-HORN circles lie between plus 0.6 and plus 2.7 points on six datasets, near zero on Path and at minus 2.3 on Retina, whereas all Bottleneck and MultiStage markers lie close to zero. In the Inertia minus Leaky panel, the Patch-HORN circles are mostly below zero, and in the Leaky minus Residual panel mostly above zero with wide intervals; Bottleneck and MultiStage stay near zero except on Retina.}
\end{figure}

With a constant drive, neither inertia nor the restoring force provided a consistent benefit across datasets (Fig.~\ref{fig-ladder}).
In MS the restoring force changed AUROC by $-0.67$ to $+0.37$ percentage points, with the interval excluding zero on only two datasets and below zero in both; on PathMNIST it is too wide to exclude effects of about two points.
BN behaved the same way: no restoring-force comparison there had a 95\ts\% interval entirely above zero.

PT behaved differently, but not simply better.
In the inertia--leaky comparison AUROC fell on five datasets, and the restoring force then raised it on six ($+0.62$ to $+2.74$ points), lowered it on RetinaMNIST and left PathMNIST undecided.
DHO exceeded leaky on only three datasets and underperformed it on one, with 95\ts\% intervals excluding zero.
The leak provided the most consistent benefit in PT, with 95\ts\% intervals above zero on four datasets; in MS and BN, all corresponding intervals included zero.

\subsection{Baselines and cost}
\label{0000-sec-res-base}

\begin{table}[t]
	\caption{Test AUROC (\%, mean over five seeds). Bold marks the best of the five compact models per row; the ResNets (RN-20, RN-18) are context references, not tuned per dataset. The last column gives the paired difference MS-DHO minus TinyCNN-12, the same network without the block, with its 95\ts\% interval and an asterisk where it excludes zero. Differences were computed before rounding.}
	\label{0000-tab-main}
	\small
	\begin{tabular*}{\textwidth}{l@{\extracolsep\fill}lllllll|l}
		\hline
		Dataset & MS & CNN-12 & CNN-14 & RN-20 & RN-18 & BN & PT & MS $-$ CNN-12 \\
		\hline
		Blood  & 99.67 & 99.65 & 99.65 & 99.48 & 99.75 & \textbf{99.69} & 99.08 & $+0.02$ $[-0.05, +0.08]$ \\
		Path   & 96.86 & 96.94 & 96.21 & 96.97 & 98.38 & \textbf{97.24} & 95.90 & $-0.08$ $[-2.03, +1.87]$ \\
		OrganA & 99.53 & \textbf{99.57} & 99.53 & 99.37 & 99.71 & 99.53 & 98.48 & $-0.04$ $[-0.08, -0.01]$* \\
		Derma  & 92.44 & 92.38 & \textbf{92.46} & 87.53 & 91.21 & 92.38 & 90.24 & $+0.07$ $[-0.44, +0.57]$ \\
		OCT    & \textbf{95.58} & 95.42 & 95.44 & 94.46 & 94.56 & 94.67 & 92.32 & $+0.16$ $[-0.38, +0.69]$ \\
		Retina & \textbf{73.52} & 72.47 & 73.21 & 70.77 & 71.98 & 72.96 & 70.95 & $+1.04$ $[-2.38, +4.47]$ \\
		Tissue & \textbf{91.78} & 91.24 & 91.47 & 91.47 & 92.86 & 91.58 & 86.60 & $+0.54$ $[+0.39, +0.69]$* \\
		OrganS & 97.37 & \textbf{97.40} & 97.36 & 96.78 & 97.11 & 97.26 & 94.38 & $-0.04$ $[-0.24, +0.17]$ \\
		\hline
	\end{tabular*}
\end{table}

Against a conventional CNN of comparable size, the recurrent block provided no consistent performance benefit.
MS-DHO differed from TinyCNN-12 by $-0.08$ to $+1.04$ points, with the interval excluding zero on two datasets, once in each direction (Tab.~\ref{0000-tab-main}); the gain on TissueMNIST shows the conventional network is not uniformly better.
PT-DHO stayed 0.6 to 5.2 points below MS-DHO.

Its computational cost, however, was consistently higher.
Relative to TinyCNN-12, MS-DHO added about 2\ts\% parameters but required 2.2 to 2.4 times the Conv/Linear MACs, about six times the inference latency (2.50 against 0.41\ts ms per image on PathMNIST) and 5.5 to 7.1 times the training time.
PT-DHO required about 28 times the inference latency.

\subsection{State, learned dynamics and positive controls}
\label{0000-sec-res-state}

Post-hoc analysis showed that only in PT did the median node complete more than one full oscillation over the unroll ($\omega T / 2\pi$ = 1.3 to 2.1), against 0.20 to 0.24 in MS, where $\omega$ stayed near its initial values, and 0.01 to 0.36 in BN, where it was driven towards zero.
Measured as $\mathrm{RMS}(x_T)/\mathrm{RMS}(x_1)$, the inertia state grew 53- to 660-fold in PT, compared with 10- to 38-fold for DHO.

The restoring force improved performance over inertia on all three control tasks.
On the synthetic task it was worth $+25.06$ points of accuracy $[+23.08, +27.04]$, yet the smallest Conv1D achieved similar mean accuracy (DHO minus Conv1D $-0.16$ $[-0.91, +0.59]$).
On the recordings it gained $+14.16$ points $[+13.42, +14.91]$ in EEG macro-$F_1$ and $+5.52$ $[+4.79, +6.25]$ in ECG AUROC over inertia with the log-power readout, and still $+9.78$ and $+5.41$ points with the final state.
Mean scores favoured the parameter-matched 1D CNN over the log-power DHO model by 1.42 points (95\ts\% $[-0.14, +2.97]$) on EEG and by 1.15 ($[+0.16, +2.13]$) on ECG, and it trained 14 to 22 times faster per epoch; by the pre-specified test, equivalence within $\pm 2$ points was established on ECG (90\ts\% interval $[+0.39, +1.91]$) but not established on EEG ($[+0.22, +2.61]$).

\section{Discussion}
\label{0000-sec-discussion}

In the tested CNN architectures, adding the recurrent HORN block provided no consistent performance benefit for medical image classification.
In MS and BN, the drive remains constant across steps, providing no changing temporal input for the block to track. The learned frequencies remained near their initial values in MS and decreased towards zero in BN, suggesting limited adaptation of oscillatory dynamics in MS and a weakened restoring force in BN.
The positive report for a feed-forward Hamiltonian block~\cite{0000-mabrok2026} therefore addresses a different comparison: it adds depth and capacity, whereas our ablation holds parameter counts and Conv/Linear MACs fixed across recurrent cell variants.

PT is the interesting case.
There the drive changes at each step. The restoring force may help by limiting accumulated state drift, primarily recovering performance degraded by the inertia cell. The leak helped most consistently. This interpretation remains untested because the architectures also differ in step count, readout, oscillator share and absolute performance.

The positive controls show that the restoring force can improve performance on sequences with label-relevant temporal structure. They establish neither resonance as the mechanism nor general superiority over conventional networks. Our serialisation of a static image provides no privileged temporal frequency axis, although images do carry spatial frequencies.
Across the tested settings, the oscillator models showed no consistent performance advantage over parameter-matched CNNs.
The block required sequential computation and thus additional latency, its main practical disadvantage in the present form.

Our study has several limitations.
The architectures stem from an exploratory phase with visible test results, and both the extension and the signal follow-up were decided after earlier results were known; freezing the protocols before the final runs does not remove the effects of exploratory selection.
Only the learning rate was tuned, on a validation split that barely separates the candidates, with two rates at the grid edge.
The intervals cover seed variability on a fixed test set, not variability over patients or samples, and we performed neither external nor clinical validation.
Finally, MedMNIST images have only $28 \times 28$ pixels, Sleep-EDF-20 has four test subjects, we tested one model size per setting on one GPU type, and the frequency and state analyses are post hoc.
Open questions are subject-wise cross-validation, longer sequences, and analog hardware, on which a HORN has already been realised~\cite{0000-carvalho2025} and where the latency penalty need not apply.

\printbibliography

\end{document}